\documentclass[conference]{IEEEtran}
\usepackage{cite,amsmath,amssymb,graphicx,multirow,array,rotating,url,xcolor}
\usepackage[font=small,labelsep=colon,justification=justified,singlelinecheck=false]{caption}
\usepackage{subcaption}
\usepackage{fancyhdr}
\usepackage{orcidlink}
\usepackage{etoolbox}
\fancypagestyle{arxivfirstpage}{
    \fancyhf{}

    \fancyfoot[C]{%
        \parbox{\textwidth}{%
            \centering
            \footnotesize
            \par\vspace{10pt}
            Accepted for publication in the 2027 IEEE
            International Symposium on Hardware Oriented
            Security and Trust (HOST 2027).

            \par\vspace{4pt}

            \fontsize{8}{9}\selectfont
            \textcopyright~2027 IEEE.
            Personal use of this material is permitted. 
            Permission from IEEE must be obtained for all other uses, 
            in any current or future media, including reprinting/republishing 
            this material for advertising or promotional purposes, 
            creating new collective works, for resale or redistribution to servers or lists, 
            or reuse of any copyrighted component of this work in other works.
        }
    }
}
\usepackage[ruled,vlined,linesnumbered]{algorithm2e}
\graphicspath{{figures/}}
\makeatletter

\patchcmd{\@maketitle}{\vskip1.0em\par}{\vskip-0.3em\par}{}{}
\patchcmd{\@maketitle}{\par\addvspace{0.5\baselineskip}}{\par\addvspace{0pt}}{}{}
\def\@IEEENORMtitlevspace{0.6\baselineskip}
\def\@IEEEMINtitlevspace{0.4\baselineskip}
\makeatother
\begin{document}
\title{\fontsize{22}{25}\selectfont
Towards Automated Algebraic Side-Channel \\Analysis of Sequential Circuits}
\author{
    \IEEEauthorblockN{Shakil Ahmed\,\orcidlink{0009-0007-8142-7370}}
    \IEEEauthorblockA{
        University of Texas at Dallas\\
        Richardson, Texas, USA\\
        shakil.ahmed@utdallas.edu}
    \and
    \IEEEauthorblockN{Kaveh Shamsi\,\orcidlink{0000-0002-9952-4597}}
    \IEEEauthorblockA{
        Auburn University\\
        Auburn, Alabama, USA\\
        kaveh.shamsi@auburn.edu}
}
\IEEEoverridecommandlockouts
\IEEEaftertitletext{\vspace{-23pt}}
\maketitle
\thispagestyle{arxivfirstpage}
\setlength{\textfloatsep}{10pt plus 2pt minus 2pt}
\setlength{\floatsep}{10pt plus 2pt minus 2pt}
\setlength{\dbltextfloatsep}{10pt plus 2pt minus 2pt}
\setlength{\intextsep}{8pt plus 2pt minus 2pt}
\begin{abstract}
Algebraic side-channel analysis leverages formal methods such as SAT or SMT to recover secret key bits from side-channel information. For generic combinational circuits, recent pseudo-Boolean SAT-based procedures (PowerSAT attacks used in circuit deobfuscation) automate this process by iteratively generating and performing informative power queries and incrementally constraining the key space to keys consistent with the power side-channel observations until a consistent key assignment is found or the current power model is proven insufficient to determine a functionally unambiguous key. However, existing PowerSAT variants are combinational. We present a SAT-based framework for sequential side-channel analysis that operates over sequential transition-power models using incremental bounded model checking (BMC) techniques. While the base procedure is sufficient for theoretical security analysis of sequential circuits against error-free toggle-count-observing attackers, for live attacks, we use small machine learning (ML) models to map real traces to the Boolean/integer information that the algebraic side needs. We explore predicting toggle counts of subsets of wires using ML from traces, which works in practice because real traces leak more than aggregate toggle counts. We pair this with error handling and modeling on the SAT side. We evaluate our procedures using ideal and FPGA traces against small generic sequential circuits and against full-unknown-state Trivium. Our ML-algebraic hybrid framework was able to recover the 288-bit state of Trivium in its post-initialization phase in less than a minute with little circuit-specific manual work by simply feeding its sequential circuit description to the procedure.
\end{abstract}
\begin{IEEEkeywords}
logic locking, SAT attack, side-channel analysis, sequential circuits, power modeling
\end{IEEEkeywords}

\section{Introduction}

Side-channel analysis aims to recover secret information from physical leakage rather than from the functional input-output behavior of a circuit \cite{kocher1999differential}. Classical side-channel attacks such as correlation power analysis (CPA) \cite{brier2004correlation} and differential power analysis (DPA) \cite{kocher1999differential} typically iterate through all choices of the secret key (or a subvector of it) and test which key produces the best side-channel hypothesis-to-observation fit. Algebraic side-channel analysis \cite{oren2010algebraic,yu2017fast,carlet2012analysis,sun2024algebraic} takes a different route: instead of statistical and heuristic optimization, it encodes the leakage relation as equations or constraints and uses formal methods or theory solvers to recover secrets consistent with the observations. This can reduce the number of traces needed while directly leveraging the structure of the circuit and leakage model.

The first algebraic side-channel attacks (ASCA) \cite{renauld2009algebraic} used systems of equations relating side-channel observations on random inputs, to the secret, then Boolean satisfiability (SAT) solvers to find the key. Error tolerance was later added using pseudo-Boolean optimization (PBOPT) \cite{oren2010algebraic}. In the cryptographic literature, algebraic attacks use bespoke procedures for specific cipher implementations and typically query random inputs, since a few random queries often uniquely identify a high-entropy/nonlinear cipher's key. They are therefore not readily applicable to generic keyed circuits such as comparators and arithmetic circuits. PowerSAT, proposed in \cite{shamsi2019scadec}, is an automated algebraic side-channel framework for generic keyed combinational circuits developed to break generic key-based circuit obfuscation (logic locking). Given a generic keyed logic circuit and a pseudo-Boolean power model, PowerSAT finds inputs for which different keys produce different side-channels, queries the side-channel oracle, and adds the observed value as a constraint on the hidden key. Repeating this loop shrinks the feasible key space until the current power model is exhausted or the remaining constraints uniquely determine the functionality. This flow is closely related to SAT-based attacks against logic locking, except that it replaces functional outputs with power observations \cite{subramanyan2015evaluating,MGT15} using pseudo-Boolean (PB) satisfiability. PowerSAT can deobfuscate combinational comparators/point-functions with a linear number of power queries when the same from functional outputs requires exponentially many queries \cite{shamsi2019scadec}.

PowerSAT, however, is limited to combinational circuits. Sequential circuits add a temporal dimension: the attacker observes a trace over an input sequence rather than a single input pattern. This requires reasoning over sequential rather than combinational behavior, typically increasing complexity from SAT/NP-complete to model-checking/PSPACE-complete subroutines. Model-checking attacks exist for generic keyed circuit deobfuscation/learning from functional outputs using SAT-based model-checking techniques \cite{el2017reverse,shamsi2019kc2}, but the power side-channel counterpart has not been explored. In this work, we extend PowerSAT to sequential keyed circuits and make the following contributions: 
\begin{itemize}[
    \setlength{\topsep}{0pt}
    \setlength{\itemsep}{0pt}
    \setlength{\parsep}{0pt}
    \setlength{\partopsep}{0pt}
    \setlength{\IEEElabelindent}{0.6em}
    \setlength{\labelsep}{0.5em}
]
\item  We sketch a sequential PowerSAT procedure using a pair of advancing-unrolling-depth miter conditions: one searches for input sequences that distinguish two candidate keys by their power-model values, and the other searches for functional differences between the same keys. Sequences satisfying both conditions are queried and their side-channel observations constrain the key. Different SAT/UNSAT states for the two miters, paired with unbounded model checking, allow the procedure to prove key ambiguity under the current power model or functional key correctness. \item  We implement the procedure using circuit representations as constraints, so constant propagation and circuit simplification can shrink SAT instances before solving and test it against a set of sequential benchmark circuits and the stream cipher Trivium. The procedure uses incremental SAT solving to reuse learned clauses across calls. \item  While sequential PowerSAT with toggle-count (Hamming) power models allows theoretical security analysis against ideal error-free attackers, for the live attack setting, real traces need to be mapped to Boolean/integer information and error must be managed or modeled. We use machine-learning over FPGA-collected traces to map them to Hamming values that the formal side then works with. \item  We explore searching for subsets of wires the toggle count of which can be best predicted by the ML model from traces. This works in practice as real traces leak more specific toggling information than the total wire flip count. We then adjust the sequential PowerSAT procedure to use these subset wire power models. On full 288-bit unknown-state post-initialization Trivium, this enables an automated one wire, one 290-deep trace attack with a SAT solve time below a minute. This is while the full wire set power model without circuit simplification (which cuts 95\% of the condition size) cannot conclude in reasonable time (consistent with the literature on non-microcontroller full Trivium \cite{sun2024algebraic}).
\end{itemize}

The rest of the paper is organized as follows. Section II provides the background. Section III describes the sequential PowerSAT algorithm in detail. Section IV presents our experimental setup and results. Section V concludes with a discussion of limitations and future work.

\section{Preliminaries}

\subsubsection{Combinational Oracle-Guided Circuit Learning/Deobfuscation (OGCL)} Let $y=C(k, x)$ denote a keyed combinational logic circuit (of primitive combinational gates) with controllable input vector $x\in \{0,1\}^{n}$, and hidden secret key $k\in \{0,1\}^{l}$, producing observable output $y\in \{0,1\}^{m}$. Let $k_{\star }$ be the correct/target key.

A functional oracle-guided (adaptive) circuit learning attacker here is one who can make chosen (and adaptive) queries of $\hat{x}$ to a functional oracle of $C$ to obtain $\hat{y}=C(k_{\star },\hat{x})$, with the goal of trying to learn an $\epsilon$-correct key $k_{\epsilon}$ for which $\Pr(C(k_{\epsilon }, x)\ne C(k_{\star }, x))\le \epsilon$. $\epsilon = 0$ corresponds to a fully functionally correct key, i.e. $\forall x[C(k_{\epsilon =0}, x) =C(k_{\star }, x)]$.

\subsubsection{SAT-based OGCL} The well known SAT-attack \cite{subramanyan2015evaluating,MGT15,HOST17AppSAT} proposed first against logic locking is a generic OGCL procedure. It takes in the (algebraic or logic circuit) representation of $C(k, x)$ and oracle access to $C(k_{\star }, .)$. It builds a functional miter condition $\mathsf{FuncMit}=[C(k_1,x)\ne C(k_2,x)]$ and uses (circuit) SAT to search for $\hat{x},\hat{k}_1,\hat{k}_2$ that satisfy $\mathsf{FuncMit}$. Such an $\hat{x}$ input is called a discriminating input pattern (DIP) as different keys produce different functional outputs on this input. Querying this DIP on the oracle to obtain $\hat{y}=C(k_\star,\hat{x})$ must disqualify at least one of $\hat{k}_1$ or $\hat{k}_2$. The observation can be appended back to $\mathsf{FuncMit}$ as an input-output constraint $KC= [\hat{y}=C(k_{1},\hat{x}) =C(k_{2},\hat{x})]$ on the key. $\mathsf{FuncMit}\land KC$ can be solved again and the process can continue until $\mathsf{FuncMit}$ becomes unsatisfiable (UNSAT) under $KC$, at which point $KC$ must describe the set of correct keys (assuming no query or other form of error in the process).

\subsubsection{(Pseudo-Boolean) SAT-based Circuit Learning from Power Side-channels (PowerSAT)} (Combinational) PowerSAT \cite{shamsi2019scadec} extends SAT-based OGCL but uses (power) side-channels as the primary observable instead of the functional output (see Figure~\ref{fig:comb}). Here an oracle-guided side-channel attacker, instead of observing the functional output $y=$ $C(k_{\star }, x)$, observes a side-channel model $H(k, .)$. For dynamic power side-channels, a basic (glitch-free) power model can be a count of the bit flips in the circuit wires as the input transitions from $x$ to $x\oplus \delta x$:

\vspace{-12pt}
\begin{equation} H(k,(x,\delta x))=\sum_{w\in W}\alpha_w\bigl(w(k,x)\oplus w(k,x\oplus\delta x)\bigr),\label{eq:comb}\end{equation}

where $W$ is in the standard setting the set of all wires in the combinational circuit $C(k, x)$, each having a logic cone implementing the function $w(k, x)$. $\alpha_w$ can be an integer or real weight that captures the relative contribution of each wire to total power (higher capacitance wires contribute more).

Baseline combinational PowerSAT formulates a power miter $\mathsf{PwrMit}= [H(k_{1},(x, \delta x))\ne H(k_{2},(x, \delta x))]$. With the above $H$, $\mathsf{PwrMit}$ will be a pseudo-Boolean formula (due to the sum term), which can be solved using pseudo-Boolean SAT-solving techniques, chief among them is using adders, binary-decision-diagrams, or sorter circuits to replace the sum with logic circuits that can then be transformed to basic SAT and tackled with a SAT solver. Solving $\mathsf{PwrMit}\land \mathsf{FuncMit}$ finds inputs that both distinguish functionality and the power model. These power discriminating input patterns (PDIPs) are then queried on the $H$ oracle $\hat{p}=H(k_\star,(\hat{x},\hat{\delta x}))$, and the resulting input-power observation constraint $KC=[\hat{p}=H(k_1,(\hat{x},\hat{\delta x}))=H(k_2,(\hat{x},\hat{\delta x}))]$ is appended back to $\mathsf{PwrMit}\land \mathsf{FuncMit}\land KC$ and solved for another PDIP. The process can continue until the condition becomes UNSAT. At this point if the functional miter $\mathsf{FuncMit}$ is satisfiable, this is proof that the key is ambiguous (up to $KC$) under the current power model (assuming no error). If the functional miter $\mathsf{FuncMit}$ is UNSAT, this is proof that $KC$ describes functionally correct keys learned from error-free queries to $H$.

\subsubsection{Real Traces and Error} Baseline theoretic PowerSAT assumes that power queries are made error-free to $H$ directly. This can be used to analyze the theoretic security of a generic keyed circuit against $H$-observing attackers. However, in a live setting, the attacker observes real traces from around the transition point from $x$ to $\delta x$ instead of $H$. To use PowerSAT the real time-series trace captured from a query must be mapped to integers corresponding to $H$. In \cite{shamsi2023enhancing} it was shown that ML could be used for this by training a model on known trace-$H$ pairs. To increase robustness the model's output can be rounded to $B$ buckets, and PowerSAT can be adjusted to operate on $B$-coarsenings of $H$.

Mapping traces to $H$ can be error prone. Errors in the SAT-based learning loop can create UNSAT input-output constraints (which can be detected as proof of query error), or yield incorrect keys. Besides lowering $B$, modeling the error in the formal/SAT side \cite{oren2010algebraic,ahmed2025improving} is a potential solution, where pseudo-Boolean optimization or other methods \cite{ahmed2025improving} can be used to have the SAT solver try to satisfy as many constraints as possible when the full query constraint condition is UNSAT.

\subsubsection{Sequential Functional Oracle-Guided Circuit Learning} Here the target circuit $C$ is a sequential circuit which we can describe using its output and next-state combinational functions $y^t,s^{t+1}=C(k,x^t,s^t)=[O(k,x^t,s^t),T(k,x^t,s^t)]$, where $x^t$ is the controllable input at step $t$, $y^t$ is the observable output, $s^t$ is the hidden state, $k$ the static hidden key, $O$ the output function, and $T$ the next-state/transition function. This can be extracted from a sequential circuit with D-flip-flops (DFFs) by removing the DFFs and treating their inputs/outputs as $s^t/s^{t+1}$ respectively.

For sequential functional oracle-guided circuit deobfuscation/learning, the attacker can query the sequential circuit with an input sequence $x^{0:b-1}$ (by restarting it and feeding the inputs cycle by cycle) and observe the corresponding output sequence $y^{0:b-1}$, but does not have direct access to the internal state $s^{t}$. The goal of the attacker is to recover a key $k_{\epsilon}$ where $C(k_{\epsilon }, x, s)$ produces the same outputs as the circuit under the correct key $k_{\star }$, $C(k_{\star }, x, s)$ with probability $1-\epsilon$ (over all inputs and reachable states). $\epsilon = 0$ corresponds to a correct key. The initial state $s^0$ is assumed known, but an unknown initial state can be modeled with extra (virtual) key bits.

An example of a generic sequential OGCL procedure is the model-checking (MC) attack \cite{el2017reverse,shamsi2019kc2}. Here a miter and constraint refinement loop similar to the SAT-based combinational case is constructed. However, since the miter and observation constraints are now over sequential systems, the SAT calls are replaced with model-checking (MC) calls. Model checking is a PSPACE-complete problem of checking whether sequential systems described by transition relations such as $C(k, x, s)$ can reach states that satisfy certain conditions. One simple and common approach to model checking is to unroll the system up to bound $b$, i.e. create the unrolled circuit $C^{b}(k, x^{0:b-1}, s^{0})$ for $t= 0$ to $b-1$, which is a combinational circuit that describes the behavior of the sequential circuit over its first $b$ cycles starting from $s^{0}$. Then this circuit can be converted to SAT and used to check properties over the first $b$ cycles. This bounded model-checking (BMC) approach can be used for sequential circuit learning by building a functional miter that is used to search for discriminating input sequences (DISes) of depth $b$, performing the extracted queries on the oracle to collect the input-output sequence as key constraints, appending those constraints to the key condition, and repeating the process until the miter becomes unsatisfiable at a given depth. At this point the depth can be increased. We can check for termination periodically by checking to see if 1) the current key constraint describes only one key, 2) the current constraint describes only one next-state function, or 3) an unbounded model checker with the key constraint can prove no miter assertion over the reachable state space. In practice, 2 catches almost all terminations.

\begin{figure}[!t]
    \centering

    \begin{subfigure}[t]{0.4\columnwidth}
        \centering
        \includegraphics[
            width=\linewidth,
            trim={0.2cm 0 0.16cm 0},
            clip
        ]{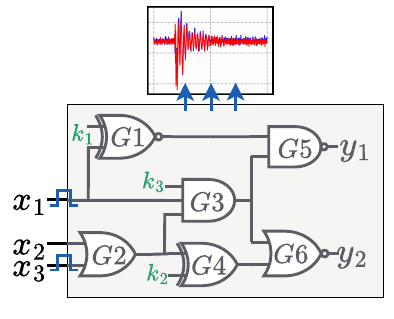}
        \vspace{-0.2in}
        \caption{}
        \label{fig:comb}
    \end{subfigure}
    \hfill
    \begin{subfigure}[t]{0.58\columnwidth}
        \centering
        \includegraphics[
            width=\linewidth,
            trim={0.2cm 0 0.3cm 0},
            clip
        ]{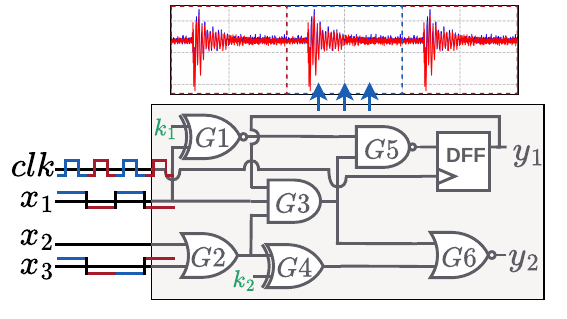}
        \vspace{-0.2in}
        \caption{}
        \label{fig:seq}
    \end{subfigure}

    \vspace{-0.05in}
    \caption{(a) Combinational vs (b) sequential circuit
    learning from side-channels settings. Attacker adaptively
    controls inputs (including clock and reset) and can toggle
    them while observing the power. In the sequential case
    a trace over multiple clock cycles is the observable.}
    \label{fig:ogcl}
    \vspace{-0.05in}
\end{figure}

\begin{figure*}[!t]\centering
\includegraphics[width=\textwidth]{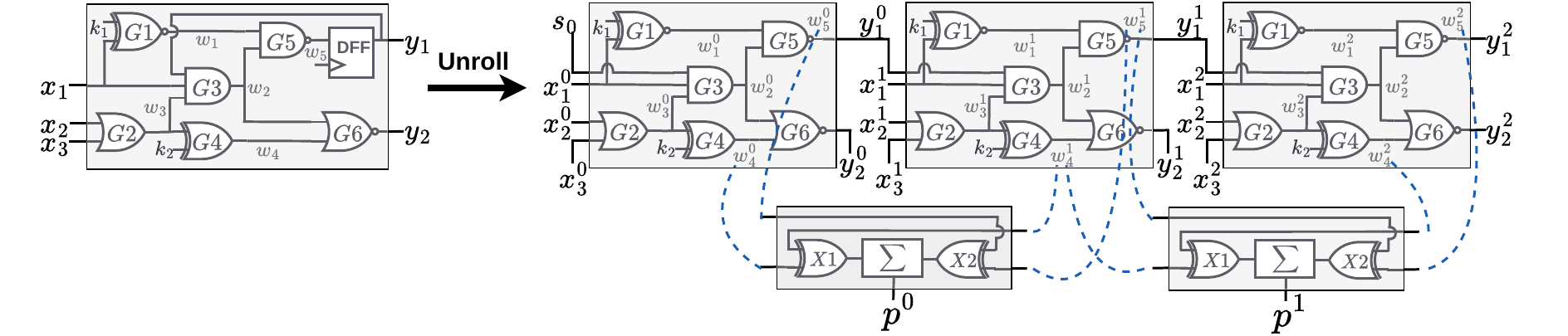}
\caption{One-row sequential unrolling with the transition power counter. The power model is represented as an integer count over the selected wires, which can later be bucketed by discarding low-order bits.}\label{fig:unroll}
\vspace{-0.05in}
\end{figure*}

\section{Sequential PowerSAT: Automated Algebraic Side-Channel Analysis of Generic Sequential Circuits}

\subsection{Threat Model}

\subsubsection{Baseline} The threat model for a sequential generic circuit learning from side-channels attacker is similar to the functional case, except that the observable is the side-channel $H$ rather than the functional output. The attacker has the Boolean/algebraic description of the target circuit $C$ as a sequential circuit and $O$ and $T$ as output and transition circuits. He can reset the circuit to its known initial state $s^{0}$, and apply input sequences and observe the side-channel (power in our case) cycle by cycle that is produced by a (power) side-channel model $p^t=H(k,x^t,s^t)$ that is also (algebraically) known to the attacker (see Figure~\ref{fig:seq}).

\subsubsection{Variants} A couple of threat model variants here include: 1) the above, but allowing the attacker to also observe the functional output. 2) the above, but with an unknown initial state $k_{s^0}$.

The sequential PowerSAT procedure that we will propose can be adapted to both variants easily. Observable outputs can easily be added to the constraint machinery. Unknown initial states can be captured by treating the initial state variables as unknown keys $k_{s^0}$ with some minor engineering.

\subsubsection{Real Traces and Error} We handle real traces and error the same way as combinational PowerSAT. The baseline procedure works as if it can make queries directly to $H$ absent noise and error which can be used for theoretical security analysis under error-free leakage model $H$. For live real attacks, real traces must be mapped to ($B$-coarsenings of) $H$ by a secondary procedure (our ML frontend here), and error-tolerant variants of the procedure need to be used.

\subsection{Sequential Power Model}

\subsubsection{Transition Power Model} For the combinational case, PowerSAT counts togglings as the combinational input changes from $x$ to $\delta x$. For the sequential case, internal state transition occurs on the edge of the clock. As such, we can capture power at each transition by counting bit flips between one frame and the next:

\vspace{-12pt}
\begin{equation} p^t=\sum_{w\in W}\alpha_w\cdot(w^t\oplus w^{t+1}).\label{eq:seq}\end{equation}
\vspace{-12pt}

Where $w^t$ is the wire $w$'s value in cycle $t$ and $W$ is the wire set which is typically all the wires including the inputs that toggle between the frames, and DFF inputs (next state) and outputs (current state), all weighted by $\alpha _{w}$.

The sequential power trace of length $d$ is $P^{0:d-1}=(p^0,p^1,\ldots,p^{d-1})$.

\begin{figure}[!t]\centering
\includegraphics[width=\columnwidth]{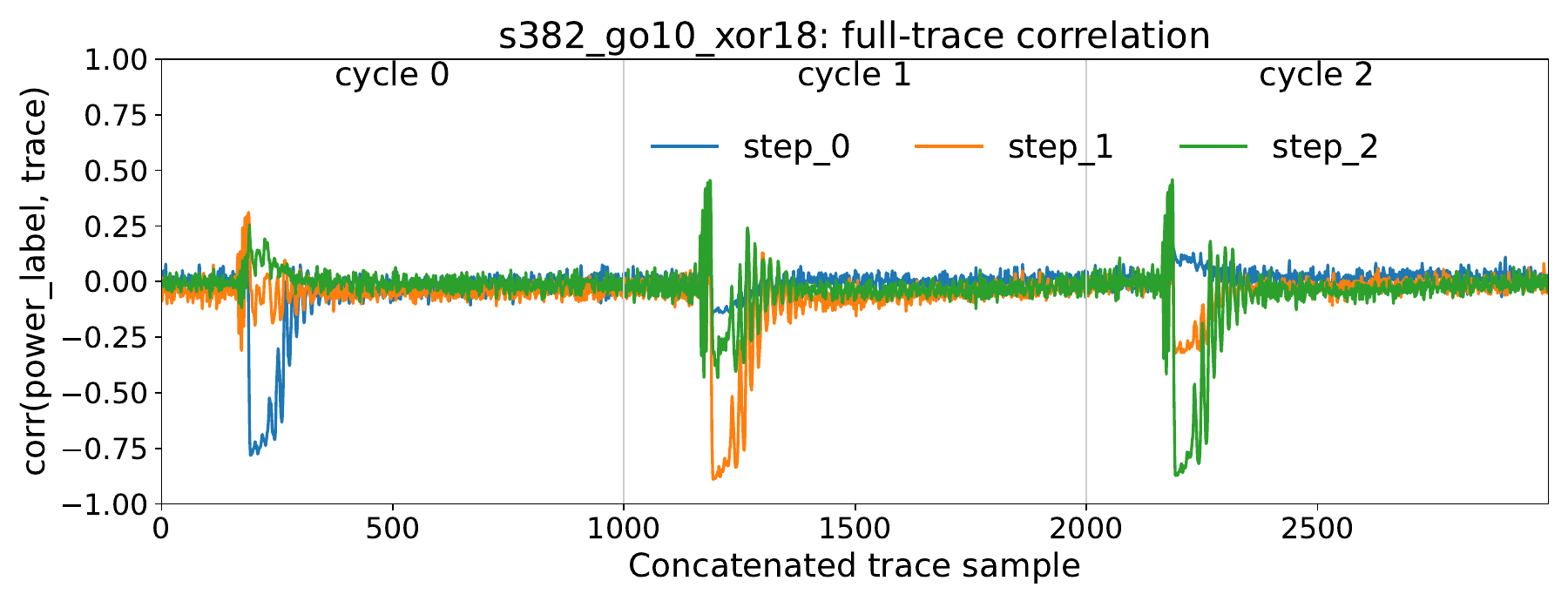}
\caption{Correlation sanity check for the \texttt{s382\_go10\_xor18} full trace.}\label{fig:corr}
\vspace{-0.05in}
\end{figure}

Figure~\ref{fig:corr} illustrates that the measured trace and the transition power model in different cycles for one of our benchmark circuits collected from our experimental trace setup (explained in Section IV). We can see that the correlation spikes for different cycle models align with the expected transition points in the trace, which validates the sanity of our trace collection and power modeling setup.

\subsubsection{Wire Subset Power Models} For a basic toggle-sum power model, $W$ is the set of all wires that can transition. This is a good model for theoretical security analysis against total wire toggle counts. But real power traces leak more information than the total toggle count. Different toggle arrival times can contribute to the power signal at different times which can leak individual wire transitions. Glitches resulting from differing arrival times in the circuit can contribute to further leakage.

An approach that we use in this work to capture this extra leakage is using wire sets $W^\prime$ that are subsets of all wires $W^\prime\subset W$, in the power model Equation~\ref{eq:seq}. That means the attacker rather than observing the total wire toggle count over all wires in the circuit, can observe the toggle count of a smaller wire set $W^\prime$. In the extreme, a singleton wire set $|W^\prime|= 1$ captures an attacker that is able to determine whether an individual wire has made a transition. This resembles the probing model used in the masking literature \cite{ishai2003private}, where the attacker is assumed to be able to probe individual wires, except that the attacker is observing whether a wire toggles rather than its pure state (when $|W^\prime|= 1$). Larger wire subsets $W^\prime$ correspond to bigger aggregates of switching sums and therefore less insight for the attacker into the switching status of individual wires.

How practical is this model? We find in our experiments that ML models can with varying accuracy retrieve wire subset switching sums from real FPGA power traces with a 1000-trace training data set. On Trivium, we found a singleton wire subset that enables our one-trace minute attack whereas the full wire set power models on Trivium overwhelm our SAT solver.

\subsubsection{Bucketing/Coarsening} The sequential power model $H$ here returns an integer inside $[0,|W|]$ at cycle $t$ (when all $\alpha_i=1$). The baseline theoretical sequential PowerSAT operates as if each side-channel query returns an exact integer matching the precise toggle count described by $H$. While this is useful for theoretical security analysis, in the practical setting, real traces need to be mapped to toggle count integers which can be an error-prone process. Besides formalizing error in the solver which we will discuss later, another idea for improving robustness in the practical setting, is to operate on a rounding of $H$ to $B$ buckets \cite{shamsi2023enhancing}. The lower the bucket count, typically the lower the error in mapping traces to that many buckets (using ML). The lowest informative bucket count is 2, in which a trace needs to be mapped to only two possible categories: toggle counts larger than the mid point $|W|/2$, and those below. The maximum bucket count $B=|W|+ 1$ is just the raw $H$ integer power model at cycle $t$.

\subsubsection{Power Model Circuit} The sequential power model will be used in our procedure to build power miters and power constraints that result from input sequence queries. These conditions are represented as logic circuits in our implementation so that circuit simplification followed by circuit-to-SAT can be used for solving. The sequential power model circuit can be built by unrolling the sequential circuit up to depth $d$, then XORing wires from adjacent frames ($w^t\oplus w^{t+1}$) to capture toggles on the wires in power model wire set $W$. Then attaching bit adder circuits to sum the toggle bits and produce the integer power sum $p^{t}$. Figure~\ref{fig:unroll} shows the one-row unrolling and the associated power counter used in this formulation.

Note that this approach lends itself naturally to bucketing. Right-shifting the output of the bit adder discards low-order bits; the number of retained bits determines the bucket count $B$. So bucketing ends up reducing the size of the constraint circuits, which in turn leads to smaller SAT instances.

\subsection{Learning Power Buckets from Traces}

We can use a machine learning profiling approach for mapping traces to (subset wire) power model values. We collect a set of traces from known power models $H(k, x^{t}, s^{t})$. This can be done by programming the input, key, and state vector in the circuit with known values and collecting traces and storing the trace $\tau$ and the power model value (toggling sum) $p^t$ as the label. An ML model can then be trained to go from the trace (as a time-series vector) to the $p^t$ value. If the model is trained for a single cycle, it can be used to map multi cycle traces by cutting the $d$-cycle trace into $d$ segments and passing them to the ML mapper.

This does carry the same restrictions though as other profiling-based side-channel attacks in that it can require key reprogrammability \cite{chari2002template}. For logic locking cases where the key is non-volatile programmed, other approaches may need to be used, such as profiling with high-quality simulation data, or from a surrogate key-controllable device. One of the advantages of ML-algebraic-hybrid attacks is this division of labor between the ML side that is focused on learning from the trace the $p^t$ mapping, while the formal SAT side is focused on solving the complex system of equations that relate the key to $p^{t}$. It was shown in \cite{shamsi2023enhancing} how ML models struggle to go from traces directly to longer keys (part of why most of the end-to-end ML side-channel literature is focused on 8/16/32-bit microcontroller implementations \cite{das2019x,kumar2022sidechannel}), exactly what the algebraic side through SAT solving handles in PowerSAT.

Toggle count power model observables over subset wire sets $W^\prime\subset W$ correspond to more information than the total toggle sum. Subset wire modeling in PowerSAT-style attacks is a novel concept that we explore in this work with impressive results as we will see later. We find that ML models can indeed predict small even singleton wire set toggling statuses from traces.

Note that the fact that subset wire power models are learnable from traces is not entirely due to differential delay and glitches in the circuit. Part of it can be due to the fact that the distribution of $p^t$ over $W$ is not independent of the distribution of $p^t$ over $W^\prime\subset W$. This is why training an ML model to go from total toggle counts to subset wire toggle counts can yield better-than-random prediction accuracy absent any real traces. Training on trace-to-$p^t$ examples for subset wires can make the ML model automatically pick up on both sources of information.

\subsection{Sequential PowerSAT}

With the above ingredients out of the way, we are now ready to describe the sequential PowerSAT procedure loop.

\subsubsection{Miters} Sequential PowerSAT maintains two bounded miters over the current key condition $KC$. The power miter $\mathsf{SeqPwrMit}_{b_p}$ searches for an input sequence whose transition-power trace separates two candidate keys at the current power horizon $b_{p}$. The functional miter $\mathsf{SeqFuncMit}_{b_f}$ searches for a possibly different bounded input sequence on which those same two keys produce different circuit outputs at the current functional horizon $b_{f}$. These are the two fronts of the attack: the power front advances when the current power abstraction stops yielding distinguishers, and the functional front advances when the current bounded functional search can no longer witness output disagreement.

The solver is asked to solve the AND of the two miters under $KC$. This corresponds to searching for a pair of candidate keys inside $KC$ for which there exists an input sequence that produces different output functions at depth $b_{f}$ and an input sequence that produces different power model values at depth $b_{p}$. If this joint condition is satisfiable, the attack extracts the power-distinguishing sequence, queries the oracle for the corresponding power values, and adds the resulting power observation constraint back into $KC$. If the joint query is UNSAT, the implementation must determine which front actually failed. To do this more efficiently we can use assumptions for the miters and study the UNSAT core \cite{minisat2009}. If one of the miter literals is absent from the core, it was not needed for that UNSAT proof and the other is the culprit. If both literals are present, a second solve is needed to pinpoint the culprit.

\subsubsection{Termination Checks} Whenever the joint miter at a specific bound becomes UNSAT, we can increase the specific bound as we discussed above. But if there exist no more functional or power distinguishing sequences under the current key condition, the miters will remain UNSAT for all possible bounds. We can however use a technique from the model-checking-based functional sequential circuit learning attack \cite{shamsi2019kc2} to detect termination. We can release the initialization condition on the miters, and check them at depth-1. This asks whether starting from any free possible initial state, the target miter can be asserted one step away. If the answer is no (via UNSAT solve status), then the miter cannot be asserted anywhere in the $2^{|s|}$-large state space, let alone the reachable state space. If the miter can be asserted, this means that increasing the bound may discover more power or functional distinguishers.

\subsubsection{Termination Status} If the functional miter is proven UNSAT via the termination check over all states, in the no-query-error theoretical setting, $KC$ at this point will describe the set of provably functionally correct keys. This means a functionally correct key is learnable from queries to $H$. If the power miter is proven UNSAT via the termination check while the functional miter is not, then the current power model is exhausted: the attack cannot derive more power distinguishers from that abstraction, while the functionality remains ambiguous under the current key condition. This is a proof of key ambiguity under all possible $H$-oracle-guided attacks on the circuit $C$. This is an advantage of PowerSAT-style algebraic attacks in that (in the theoretical zero-query-error model) they can be used to mine for proofs of security for generic circuit $C$ and power model $H$. This is something that typical cipher-specific algebraic side-channel attacks using random queries \cite{oren2010algebraic} cannot provide. At this point in the attack, the final key condition can be studied further to either enumerate remaining keys, or use backbone or settled-key detection \cite{shamsi2019kc2} tests to identify key bits that are fixed inside $KC$.

Algorithm~\ref{alg:seq} summarizes the procedure.

\begin{algorithm}[!ht]
\footnotesize
\caption{Sequential PowerSAT}\label{alg:seq}
\KwIn{Locked sequential circuit $C$, initial power bound $b_0$, maximum bound $b_{\max}$, oracle under correct key $k_\star$}
\KwOut{Recovered key, enumerated key set, settled key, or residual key condition $KC$}
$KC\leftarrow\top$, $b_p\leftarrow b_0$, and $b_f\leftarrow b_0$\;
Construct $\mathsf{SeqPwrMit}_{b_p}$ and $\mathsf{SeqFuncMit}_{b_f}$\;
\While{$b_p\le b_{\max}$ and $b_f\le b_{\max}$}{
$J\leftarrow KC\land(a_p\to\mathsf{SeqPwrMit}_{b_p})\land(a_f\to\mathsf{SeqFuncMit}_{b_f})$, omitting a front whose bound exceeds $b_{\max}$\;
Solve $J$ under assumptions $a_p$ and $a_f$\;
\eIf{$J$ is satisfiable}{
Extract a power-distinguishing sequence $(u^{0:b_p-1})^\dagger$ and candidate hypotheses $k_1^\dagger,k_2^\dagger$\;
Query the oracle and obtain the power trace $(p^{0:b_p-1})^\star=H_{b_p}(k_\star,(u^{0:b_p-1})^\dagger)$\;
Define the sequential observation constraint $\mathsf{SeqObs}_{b_p}(k,(u^{0:b_p-1})^\dagger,(p^{0:b_p-1})^\star)$\;
$KC\leftarrow KC\land\mathsf{SeqObs}_{b_p}(k_1,(u^{0:b_p-1})^\dagger,(p^{0:b_p-1})^\star)$\;
$KC\leftarrow KC\land\mathsf{SeqObs}_{b_p}(k_2,(u^{0:b_p-1})^\dagger,(p^{0:b_p-1})^\star)$\;
}{
Build the free-init depth-1 functional termination miter $\mathsf{SeqFuncTermMit}_{1}$\;
\If{$KC\land\mathsf{SeqFuncTermMit}_{1}$ is unsatisfiable}{Return $KC$ as a functionally correct key condition\;}
Build the free-init depth-1 power termination miter $\mathsf{SeqPwrTermMit}_{1}$\;
\If{$KC\land\mathsf{SeqPwrTermMit}_{1}$ is unsatisfiable}{Enumerate the remaining keys or run settled-key detection via backbone tests on $KC$; Return the resulting key set or settled key\;}
Use the UNSAT core and separate solves to identify the bounded UNSAT culprit miter\;
\If{$KC\land\mathsf{SeqPwrMit}_{b_p}$ is unsatisfiable}{
$b_p\leftarrow b_p+1$\;
\If{$b_p\le b_{\max}$}{Extend $\mathsf{SeqPwrMit}$ by one bound\;}}
\If{$KC\land\mathsf{SeqFuncMit}_{b_f}$ is unsatisfiable}{
$b_f\leftarrow b_f+1$\;
\If{$b_f\le b_{\max}$}{Extend $\mathsf{SeqFuncMit}$ by one bound\;}}
}}
Return $KC$ and report exhaustion of the bounded search\;
\end{algorithm}

\subsection{Error Handling and Error Modeling}

\subsubsection{Query Error Impact on Sequential PowerSAT} The above procedure can be used for theoretical side-channel security analysis in the query-error-free regime. For practical attacks however, the presence of query error can derail the sequential PowerSAT procedure in several different ways. When $\hat{p}^t\ne p^t=H(k_\star,x^t,s^t)$ is included in the observation condition it can cause several issues: 1) It can make the joint power and functional miter constrained on $KC$ UNSAT earlier than it should, which can terminate the attack on an incorrect/incomplete $KC$. 2) It can make $KC$ itself UNSAT. This is a case where sequential PowerSAT can prove the presence of query error, as an UNSAT $KC$ should not accumulate absent query error.

\begin{figure}[!t]\centering
\includegraphics[width=\columnwidth]{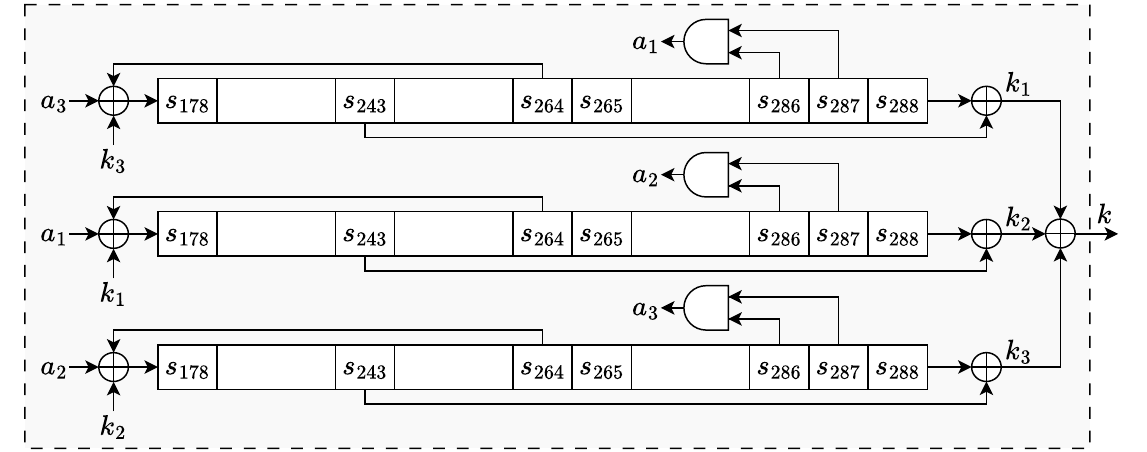}
\caption{Trivium sequential circuit. $s_{288}$ is our one-wire one-trace attack target wire.}\label{fig:trivium}
\end{figure}

\begin{figure*}[!t]\centering
\includegraphics[width=.85\textwidth]{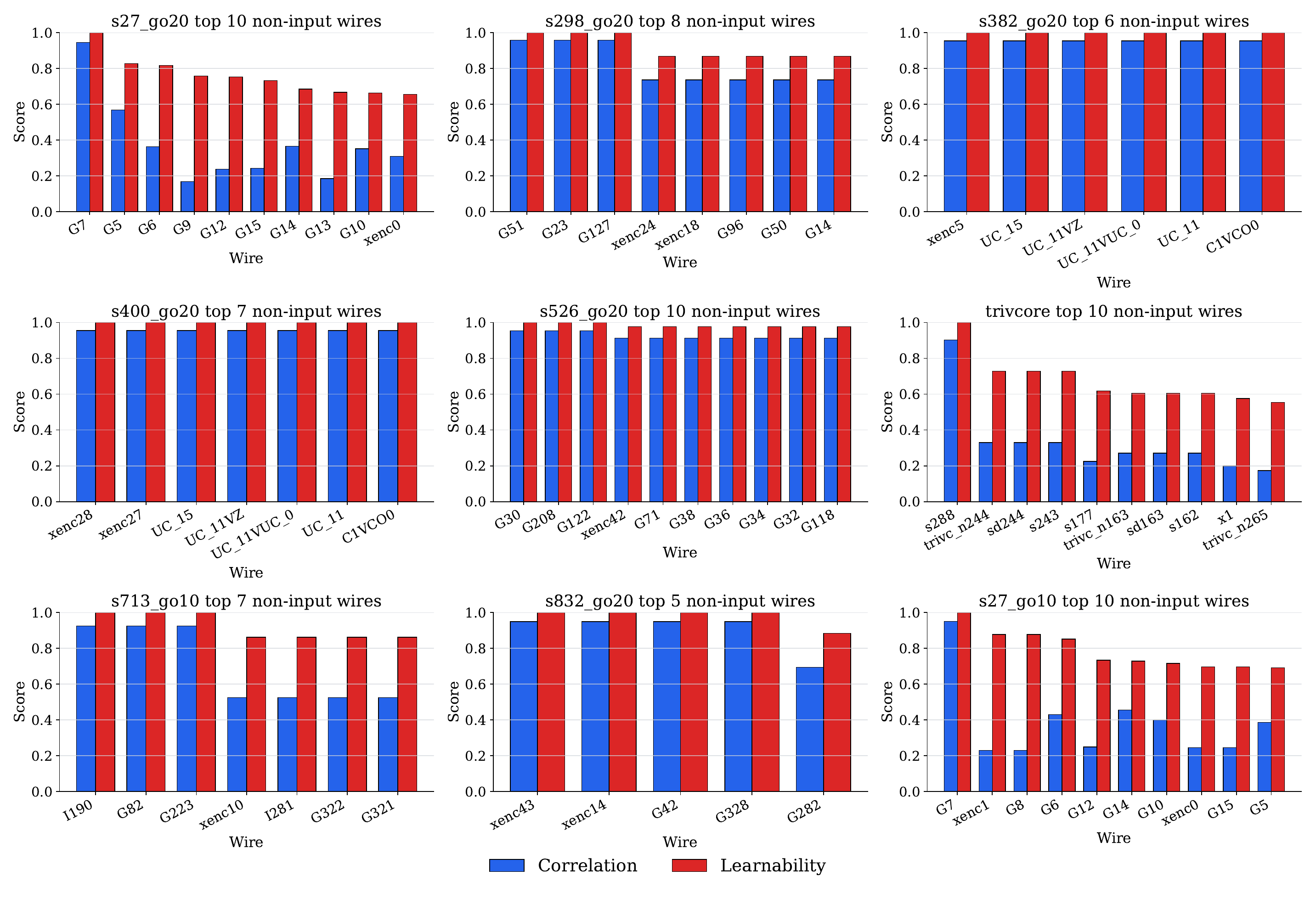}\vspace{-13pt}
\caption{Representative top-wire learnability grid. ``xenc'' are wires introduced by XOR/XNOR insertion. Other wire names are from the original benchmarks.}\label{fig:learnability}
\vspace{-0.05in}
\end{figure*}

\begin{table}[!t]
    \centering
    \scriptsize
    \setlength{\tabcolsep}{6pt}
    \setlength{\arrayrulewidth}{0.4pt}
    \setlength{\doublerulesep}{2pt}
    \renewcommand{\arraystretch}{1.0}

    \begin{tabular}{l|r|r|r|r|r}
        \hline\hline
        Benchmark & Gates & DFFs & Outputs 
        & $|K|_{10\%}$ & $|K|_{20\%}$ \\
        \hline
        s27     & 13  & 3   & 1  & 2  & 3  \\
        s298    & 133 & 14  & 6  & 14 & 27 \\
        s344    & 175 & 15  & 11 & 18 & 35 \\
        s349    & 176 & 15  & 11 & 18 & 36 \\
        s382    & 179 & 21  & 6  & 18 & 36 \\
        s400    & 185 & 21  & 6  & 19 & 37 \\
        s444    & 202 & 21  & 6  & 21 & 41 \\
        s526    & 214 & 21  & 6  & 22 & 43 \\
        s713    & 412 & 19  & 23 & 42 & 83 \\
        s832    & 292 & 5   & 19 & 30 & 59 \\
        Trivium & 14  & 288 & 1  & -- & -- \\
        \hline\hline
    \end{tabular}

    \caption{Sequential ISCAS benchmark set used in the
    locked-circuit experiments, plus the Trivium state
    benchmark used for deep-trace evaluation. Keys are
    inserted by random XOR/XNOR locking at 10\% and 20\%
    gate overhead for the ISCAS circuits; the Trivium
    (see Figure~\ref{fig:trivium}) row is not
    overhead-parameterized.}
    \label{tab:bench}
\end{table}

\subsubsection{Error Handling} A simple approach is to check $KC$ at termination for UNSATness. If UNSAT, this means that at least one query was erroneous. The procedure can try to drop the last or a randomly picked query constraint from $KC$ and repeat the procedure from that checkpoint. This will allow keeping $KC$ satisfiable, but at that point formal guarantees on the correctness of the key condition and proofs of security/insecurity from termination $KC$ no longer hold. Pseudo-Boolean optimization can be used as well \cite{ahmed2025improving} to try and satisfy the maximum number of queries in cases where random querying is used instead of the miter queries.

\subsubsection{Error Modeling} We can also consider explicit error modeling inside the SAT instance \cite{oren2010algebraic}. Let the queried trace have depth $L$. We define the block size $b_l$ and the per-block error budget $T$. We partition the trace into non-overlapping contiguous blocks $B_1,\ldots,B_{\lceil L/b_l\rceil}$ and introduce mismatch indicators $e_t\in\{0,1\}$ for each time step, where $e_t=1$ means the modeled power value at time $t$ is allowed to disagree with the observed query. For each block $B_i$ of length at most $b_{l}$, we constrain the mismatch count by the pseudo-Boolean inequality $\sum_{t\in B_i} e_t\le T$. Thus, a trace of depth $L$ permits at most $E_{\max}=\lceil L/b_l\rceil T$ modeled mismatches.

This condition is itself pseudo-Boolean and can be modeled with an adder. The non-overlapping block segmentation allows bounded local corruption of the query while still forcing most of the trace to agree with the modeled transition power and limiting the growth of the pseudo-Boolean error-modeling adder. In effect, the attack no longer assumes an exact trace; it assumes that every block of length $b_l$ contains at most $T$ bad samples. That model is strong enough to capture sparse local errors, but weak enough to let the solver tolerate imperfect deep traces instead of collapsing immediately to an inconsistent $KC$.

This type of error modeling can be used in the theoretical setting to study the impact of error on key learning. The error modeling can make $KC$ expand/loosen and capture more key possibilities, which can be enumerated and studied for key bit probability, key bit backbones under error, etc. We use this in our Trivium attack to show that a few bits of query error turn $KC$ from singleton to larger than 128.

\section{Experimental Setup}

We implemented the formal procedures in C++ and the learning routines in Python. We used the CaDiCaL SAT solver \cite{cadical}, which performed best in our early testing, and ABC for circuit simplification \cite{ABC}. Computational PowerSAT tasks were run on an AMD EPYC server with 128 CPU cores and 128 GB of RAM. Power traces were collected with a PicoScope 5000 series oscilloscope and a ChipWhisperer UFO board using the Spartan CW308T-S6LX9 target \cite{chipwhisperer_s6lx9}. Each trace used in trace mapping learning and attack was formed by averaging 128 repeated measurements of the same transition. Since the target circuits are sequential, we emulate transition power by repeatedly driving the current-frame input and state into the next-frame input at the oscilloscope trigger rate, so each acquisition corresponds to a controlled one-step state transition.

\subsubsection{Benchmarks} We use locked sequential ISCAS circuits. We use random XOR/XNOR locking as a simple example of low-overhead high-entropy locking with a wide key-to-non-key interaction on the circuit for profiling and demonstration purposes, as opposed to low-entropy point-function locking which inserts a comparator in one point in the circuit, or high-overhead eFPGA-style strong locking. We perform some experiments on comparator/point-function-style sequential locking that we report on specifically. As for our cryptographic relevant example we use Trivium, as it has a tiny 10-gate combinational next-state logic, where the complexity lives entirely in the sequential unrolled algebraic structure (unrolling to the depth needed for 288-key learning with the full wire set power model in the post-initialization phase creates a raw SAT model with 4.2M variables and 11M clauses).

\begin{table}[!t]
\centering
\scriptsize
\setlength{\tabcolsep}{2pt}
\renewcommand{\arraystretch}{1.15}

\resizebox{\columnwidth}{!}{%
\begin{tabular}{c|c|c|rrrrl|c|c|rrrrl}
\hline
\rotatebox{90}{Bench} & \rotatebox{90}{\#k/OH} & $W^\prime$ & \#PD & T(s) & LQ & MD & Term & \rotatebox{90}{Bench} & \rotatebox{90}{\#k/OH} & \#PD & T(s) & LQ & MD & Term \\
\hline
\multirow{12}{*}{\rotatebox{90}{s27}} & \multirow{6}{*}{\shortstack{10\\2}} & ALL & 1 & 0.2 & 0 & 1 & PFT & \multirow{12}{*}{\rotatebox{90}{s400}} & \multirow{6}{*}{\shortstack{10\\19}} & 19 & 608.8 & 157.4 & 56 & CK[32] \\
 &  & T50 & 2 & 0.26 & 0.01 & 1 & PFT &  &  & 137 & 653 & 571.6 & 18 & CK[32] \\
 &  & T25 & 2 & 0.21 & 0.01 & 1 & PFT &  &  & 1 & 608.2 & 0.18 & 467 & CK[32] \\
 &  & T10 & 2 & 0.28 & 0 & 1 & PFT &  &  & 1 & 607.5 & 0.06 & 470 & CK[32] \\
 &  & T5 & 2 & 0.27 & 0 & 1 & PFT &  &  & 1 & 606.8 & 0.09 & 419 & CK[32] \\
 &  & T1 & 0 & 1.27 & -- & 8 & NL &  &  & 1 & 606.9 & 0.19 & 424 & CK[32] \\
\cline{2-8}\cline{10-15}
 & \multirow{6}{*}{\shortstack{20\\3}} & ALL & 1 & 0.62 & 0.01 & 1 & PE/CK[2] &  & \multirow{6}{*}{\shortstack{20\\37}} & 65 & 639.9 & 172.6 & 58 & CK[32] \\
 &  & T50 & 1 & 0.54 & 0.01 & 1 & PE/CK[2] &  &  & 155 & 641.6 & 597.5 & 11 & CK[32] \\
 &  & T25 & 2 & 0.61 & 0 & 1 & PE/CK[2] &  &  & 3 & 603.7 & 0.32 & 395 & CK[32] \\
 &  & T10 & 3 & 0.69 & 0.01 & 1 & PE/CK[2] &  &  & 3 & 606 & 0.28 & 403 & CK[32] \\
 &  & T5 & 2 & 0.46 & 0 & 1 & PE/CK[2] &  &  & 3 & 605.6 & 0.42 & 386 & CK[32] \\
 &  & T1 & 0 & 2.54 & -- & 8 & NL &  &  & 4 & 608.9 & 0.22 & 439 & CK[32] \\
\hline
\multirow{12}{*}{\rotatebox{90}{s298}} & \multirow{6}{*}{\shortstack{10\\14}} & ALL & 16 & 601.3 & 2.25 & 428 & CK[8] & \multirow{12}{*}{\rotatebox{90}{s444}} & \multirow{6}{*}{\shortstack{10\\21}} & 27 & 614.6 & 40.7 & 56 & CK[32] \\
 &  & T50 & 21 & 602.1 & 4.23 & 563 & CK[16] &  &  & 38 & 617 & 171.6 & 60 & CK[32] \\
 &  & T25 & 23 & 601.8 & 5.15 & 650 & CK[16] &  &  & 2 & 603.6 & 0.17 & 409 & CK[32] \\
 &  & T10 & 1 & 602.8 & 0.01 & 518 & CK[32] &  &  & 1 & 605.8 & 0.01 & 460 & CK[32] \\
 &  & T5 & 23 & 601.9 & 4.6 & 746 & CK[16] &  &  & 2 & 604.9 & 0.19 & 434 & CK[32] \\
 &  & T1 & 1 & 602.8 & 0.01 & 534 & CK[32] &  &  & 1 & 605.8 & 0.03 & 872 & CK[32] \\
\cline{2-8}\cline{10-15}
 & \multirow{6}{*}{\shortstack{20\\27}} & ALL & 18 & 604.2 & 5.14 & 347 & CK[32] &  & \multirow{6}{*}{\shortstack{20\\41}} & 24 & 617.9 & 210.7 & 61 & CK[32] \\
 &  & T50 & 22 & 604 & 7.29 & 412 & CK[32] &  &  & 46 & 646.3 & 417.5 & 56 & CK[32] \\
 &  & T25 & 45 & 604.5 & 13.9 & 752 & CK[32] &  &  & 130 & 660.6 & 575.7 & 47 & CK[32] \\
 &  & T10 & 2 & 602.7 & 0.01 & 487 & CK[32] &  &  & 2 & 606.2 & 0.03 & 489 & CK[32] \\
 &  & T5 & 45 & 604.5 & 16.73 & 675 & CK[32] &  &  & 128 & 692.9 & 599.5 & 42 & CK[32] \\
 &  & T1 & 2 & 602.9 & 0.02 & 466 & CK[32] &  &  & 2 & 606.8 & 0.02 & 517 & CK[32] \\
\hline
\multirow{12}{*}{\rotatebox{90}{s344}} & \multirow{6}{*}{\shortstack{10\\18}} & ALL & 15 & 2.2 & 1.18 & 5 & PFT & \multirow{12}{*}{\rotatebox{90}{s526}} & \multirow{6}{*}{\shortstack{10\\22}} & 15 & 644.7 & 214.4 & 62 & CK[8] \\
 &  & T50 & 21 & 5.51 & 4.81 & 5 & PFT &  &  & 5 & 605.9 & 0.47 & 375 & CK[32] \\
 &  & T25 & 18 & 1.19 & 0.59 & 5 & PFT &  &  & 6 & 616.4 & 0.88 & 389 & CK[32] \\
 &  & T10 & 2 & 603.1 & 0.07 & 713 & CK[32] &  &  & 2 & 621.4 & 0.06 & 504 & CK[32] \\
 &  & T5 & 18 & 1.36 & 0.82 & 5 & PFT &  &  & 6 & 619 & 0.44 & 390 & CK[32] \\
 &  & T1 & 0 & -- & -- & 254 & NL &  &  & 2 & 621.2 & 0.02 & 403 & CK[32] \\
\cline{2-8}\cline{10-15}
 & \multirow{6}{*}{\shortstack{20\\35}} & ALL & 13 & 603.8 & 2.36 & 159 & CK[32] &  & \multirow{6}{*}{\shortstack{20\\43}} & 168 & 627.2 & 596 & 8 & CK[32] \\
 &  & T50 & 8 & 603.5 & 0.33 & 496 & CK[32] &  &  & 3 & 603.9 & 0.91 & 348 & CK[32] \\
 &  & T25 & 7 & 604 & 0.56 & 537 & CK[32] &  &  & 3 & 623.2 & 0.53 & 369 & CK[32] \\
 &  & T10 & 5 & 603.8 & 0.27 & 462 & CK[32] &  &  & 0 & -- & -- & 152 & NL \\
 &  & T5 & 7 & 603.4 & 1.33 & 585 & CK[32] &  &  & 3 & 619.7 & 0.73 & 331 & CK[32] \\
 &  & T1 & 4 & 603.3 & 0.24 & 502 & CK[32] &  &  & 0 & -- & -- & 255 & NL \\
\hline
\multirow{12}{*}{\rotatebox{90}{s349}} & \multirow{6}{*}{\shortstack{10\\18}} & ALL & 11 & 3.96 & 2.7 & 3 & PFT & \multirow{12}{*}{\rotatebox{90}{s713}} & \multirow{6}{*}{\shortstack{10\\42}} & 49 & 602.9 & 19.96 & 840 & CK[32] \\
 &  & T50 & 1 & 603.7 & 0.02 & 639 & CK[32] &  &  & 44 & 602.1 & 14.58 & 507 & CK[32] \\
 &  & T25 & 1 & 604.1 & 0.02 & 659 & CK[32] &  &  & 38 & 602.2 & 11.9 & 523 & CK[32] \\
 &  & T10 & 1 & 604.5 & 0.01 & 640 & CK[32] &  &  & 68 & 602.9 & 36.65 & 490 & CK[32] \\
 &  & T5 & 1 & 604.3 & 0.02 & 645 & CK[32] &  &  & 38 & 602.8 & 8.94 & 531 & CK[32] \\
 &  & T1 & 1 & 604.1 & 0.02 & 676 & CK[32] &  &  & 66 & 603.4 & 31.75 & 338 & CK[32] \\
\cline{2-8}\cline{10-15}
 & \multirow{6}{*}{\shortstack{20\\36}} & ALL & 18 & 10.61 & 7.28 & 6 & PFT &  & \multirow{6}{*}{\shortstack{20\\83}} & 103 & 1181 & 116 & 2 & CK[32] \\
 &  & T50 & 27 & 19.88 & 17.24 & 6 & PFT &  &  & 9 & 602.1 & 1.04 & 404 & CK[32] \\
 &  & T25 & 38 & 603.8 & 13.94 & 605 & CK[16] &  &  & 103 & 158 & 1554 & 3 & CK[32] \\
 &  & T10 & 35 & 603.9 & 8.9 & 596 & CK[16] &  &  & 103 & 2167 & 214 & 3 & CK[32] \\
 &  & T5 & 38 & 605.3 & 13.25 & 605 & CK[16] &  &  & 103 & 2548 & 2514 & 3 & CK[32] \\
 &  & T1 & 3 & 602.9 & 0.21 & 550 & CK[32] &  &  & 103 & 1894 & 1865 & 3 & CK[32] \\
\hline
\multirow{12}{*}{\rotatebox{90}{s382}} & \multirow{6}{*}{\shortstack{10\\18}} & ALL & 17 & 610.6 & 133.2 & 54 & CK[32] & \multirow{12}{*}{\rotatebox{90}{s832}} & \multirow{6}{*}{\shortstack{10\\30}} & 18 & 25.93 & 12.31 & 9 & PE/CK[32] \\
 &  & T50 & 24 & 610.2 & 111.6 & 55 & CK[32] &  &  & 17 & 24.63 & 11.91 & 9 & PE/CK[32] \\
 &  & T25 & 1 & 603.9 & 0.01 & 628 & CK[32] &  &  & 20 & 28.18 & 17.51 & 10 & PE/CK[32] \\
 &  & T10 & 1 & 604.4 & 0.01 & 635 & CK[32] &  &  & 21 & 24.86 & 14.71 & 10 & PE/CK[32] \\
 &  & T5 & 1 & 603.4 & 0.03 & 547 & CK[32] &  &  & 20 & 22.85 & 10.77 & 10 & PE/CK[32] \\
 &  & T1 & 1 & 603.1 & 0.01 & 586 & CK[32] &  &  & 22 & 22.57 & 11.29 & 10 & PE/CK[32] \\
\cline{2-8}\cline{10-15}
 & \multirow{6}{*}{\shortstack{20\\36}} & ALL & 124 & 672.9 & 599.6 & 24 & CK[32] &  & \multirow{6}{*}{\shortstack{20\\59}} & 32 & 40.28 & 27.47 & 10 & PE/CK[32] \\
 &  & T50 & 189 & 655.4 & 596.3 & 11 & CK[32] &  &  & 45 & 87.05 & 48.99 & 11 & PE/CK[32] \\
 &  & T25 & 2 & 603.9 & 0.03 & 497 & CK[32] &  &  & 38 & 50.63 & 32.56 & 11 & PE/CK[32] \\
 &  & T10 & 2 & 604 & 0.03 & 884 & CK[32] &  &  & 45 & 58.67 & 45.63 & 11 & PE/CK[32] \\
 &  & T5 & 2 & 604.3 & 0.05 & 510 & CK[32] &  &  & 38 & 36.85 & 23.21 & 11 & PE/CK[32] \\
 &  & T1 & 1 & 603.7 & 0.02 & 416 & CK[32] &  &  & 44 & 43.9 & 32.86 & 11 & PE/CK[32] \\
\hline
\end{tabular}
}
\caption{Sequential PowerSAT sweep results (runtime in seconds) by benchmark, key-size/overhead pair \#k/OH, and learned power-wire model. The Term (termination) column uses compact encodings: PFT for provable functional termination; PE/CK[n] for power exhaustion with the correct key encountered in an enumerated set of size n; CK[n] for runs whose final enumeration contains the correct key after the 600s timeout on the query-mining loop; NL for no learning due to zero discriminating queries discovered. Many cases hit the 600s loop time limit as the free-init termination test can't prove termination and the procedure checks deeper and deeper bounds. After the 600s, key enumeration goes on which often finds correct keys.}\label{tab:sweep}
\end{table}

\begin{figure}[!t]\centering
\subfloat[Representative bucket-set MAE grid.]{\includegraphics[width=\columnwidth]{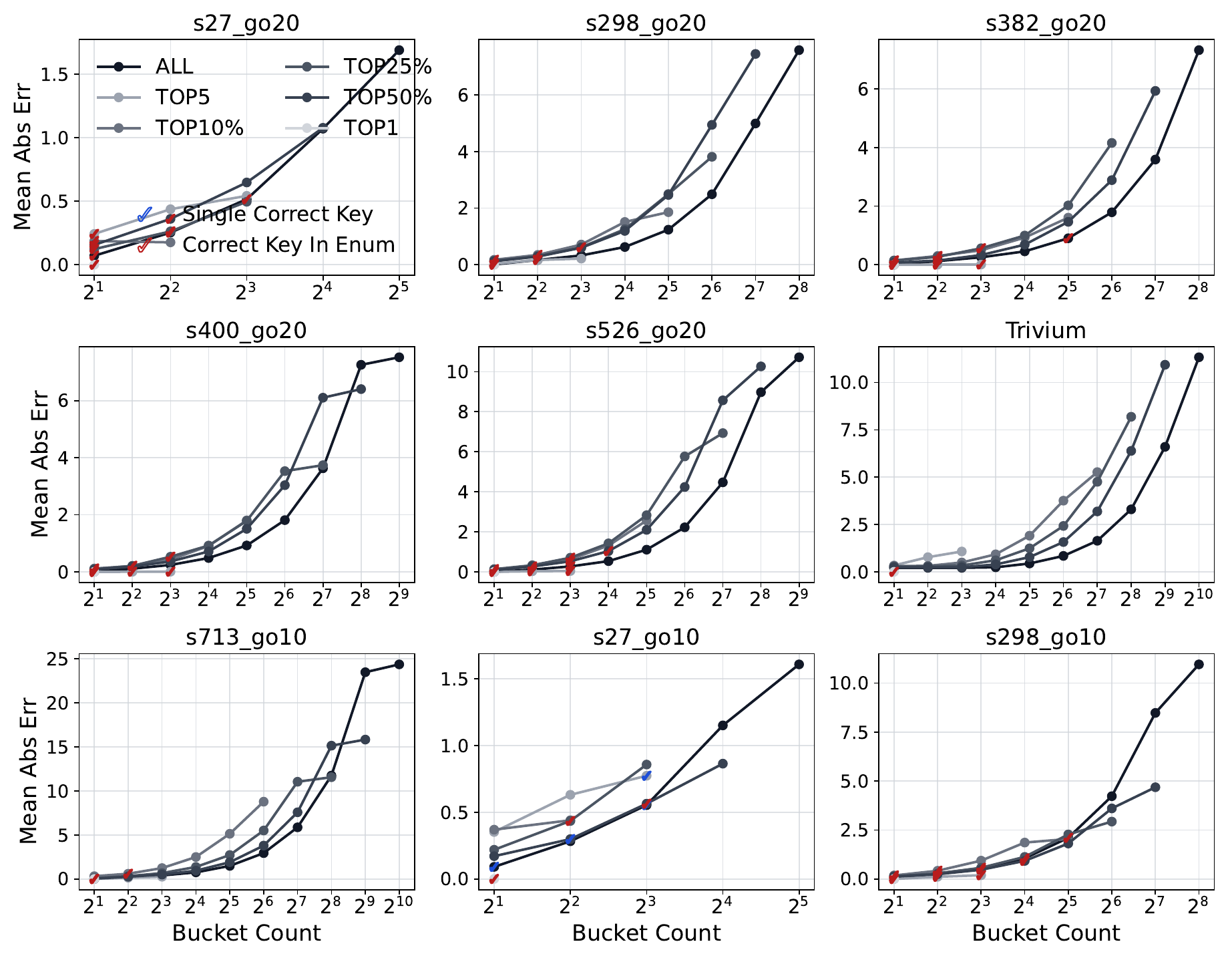}\label{fig:mae}}\\[6pt]
\subfloat[Representative bucket-set accuracy grid.]{\includegraphics[width=\columnwidth]{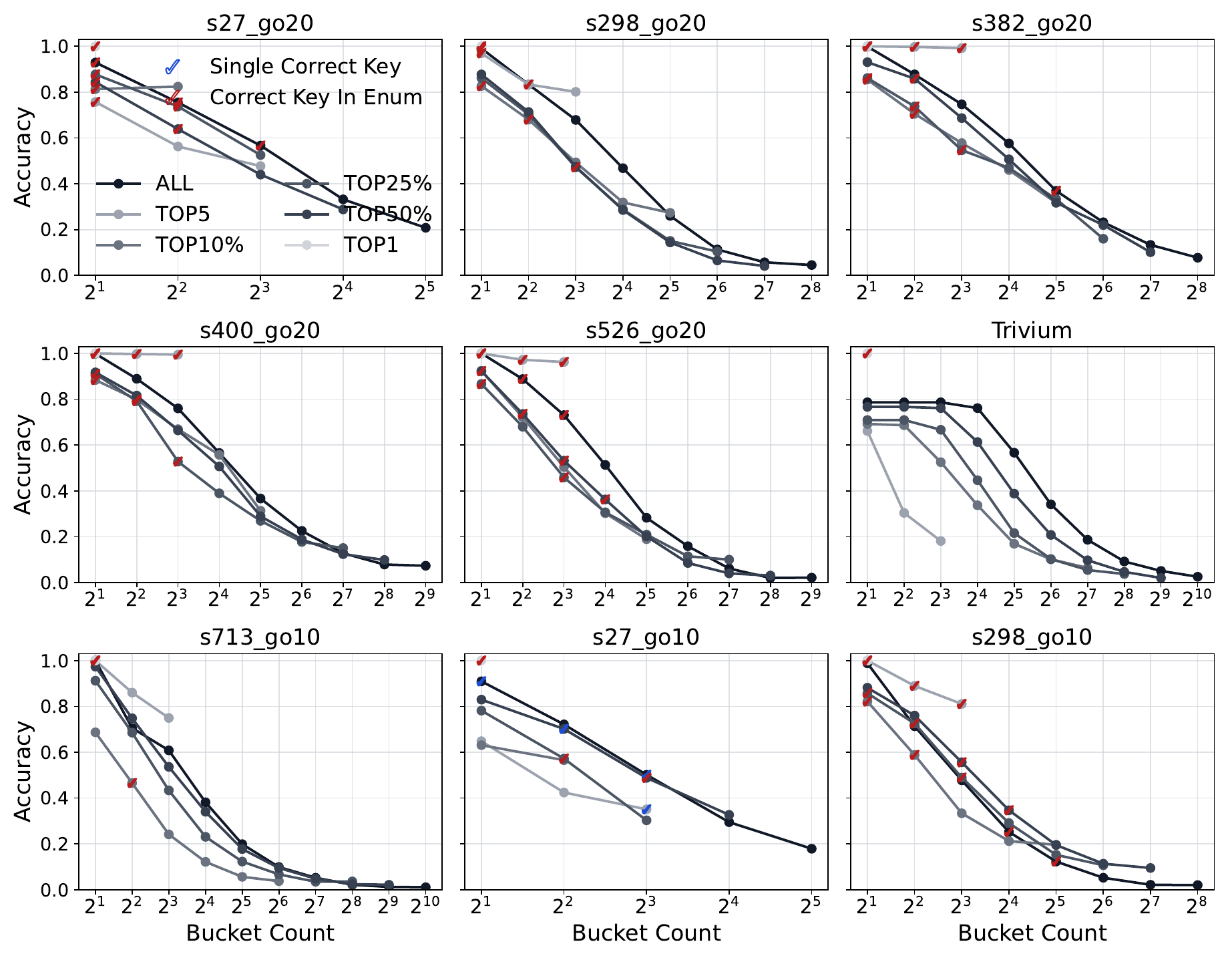}\label{fig:accuracy}}
\caption{Checkmarks indicate whether a specific bucketed model led to the correct key appearing in the final enumeration (blue when enumeration yields a single key, red when enumeration yields a set of size 32 containing the correct key). We can see that lower bucket counts produce higher accuracies while carrying less resolution for the attacker. This creates a space of possible bucket counts and wire subsets and accuracies corresponding to many different possible attack scenarios, some of which succeed (red/blue checkmarks).}\label{fig:buckets}
\end{figure}

\subsubsection{Wire set toggle correlation and learnability} We explore real trace versus wire subset power models first. We collect $1000$ traces of depth $4$ for each benchmark, each starting from a random initial state. For every candidate wire, we derived its toggle label from simulation and measured the peak correlation of this label with the observed trace waveform. We then ranked the wires by this correlation score. The wires that have the highest correlation tend to have a higher impact on the trace. As such, we hypothesized that their toggles would be more easily learnable from the trace. So they should be good candidates for building wire subset power models. We pair these high correlation wires greedily to form the subset power models used later in the attack flow: \texttt{top1} (T1), \texttt{top5} (T5), \texttt{top10\%} (T10), \texttt{top25\%} (T25), \texttt{top50\%} (T50), and \texttt{all} (ALL) represent the subsets by count/share of the highest correlation wires that were packed. These subsets let us evaluate whether a small but highly learnable portion of the circuit is sufficient to sustain the sequential PowerSAT procedure, rather than forcing the solver to reason over the full transition-power model from the outset.

\begin{table}[!t]
    \centering
    \begingroup

    \linespread{1}
    \fontsize{7}{8}\selectfont
    \setlength{\tabcolsep}{0pt}
    \setlength{\arrayrulewidth}{0.4pt}
    \renewcommand{\arraystretch}{1}

    \begin{tabular}{
        w{c}{18.58bp}|
        w{c}{17.16bp}|
        w{c}{18.58bp}|
        w{c}{18.58bp}|
        w{c}{24.25bp}|
        w{c}{14.33bp}|
        w{c}{22.1bp}
        w{c}{23.56bp}|
        w{c}{22.1bp}
        w{c}{23.56bp}
    }
        \hline
        $L$ & $b_l$ & $T$ & $E_{\max}$ & Model & HW
        & \multicolumn{2}{|c|}{no KC simp}
        & \multicolumn{2}{|c}{KC simp} \\
        \hline
        & & & & & & Time & Term & Time & Term \\
        \hline

        98 & 98 & 1 & 1 & T50 & 1 & 164.94 & 52\% & 83.87 & 51\% \\
        98 & 98 & 1 & 1 & T50 & 2 & 79.94 & 50\% & 62.36 & 51\% \\
        98 & 98 & 1 & 1 & T25 & 1 & 176.62 & 50\% & 59.48 & 54\% \\
        98 & 98 & 1 & 1 & T25 & 2 & 105.25 & 49\% & 39.18 & 55\% \\
        98 & 98 & 1 & 1 & T25 & 3 & 114.90 & 50\% & 62.76 & 56\% \\
        98 & 98 & 1 & 1 & T10 & 1 & 134.00 & 47\% & 70.33 & 48\% \\
        98 & 98 & 1 & 1 & T10 & 2 & 127.55 & 55\% & 76.59 & 51\% \\
        98 & 98 & 1 & 1 & T5  & 1 & 166.95 & 47\% & 80.15 & 53\% \\
        98 & 98 & 1 & 1 & T5  & 2 & 190.36 & 53\% & 61.36 & 49\% \\
        98 & 98 & 1 & 1 & T5  & 3 & 120.10 & 56\% & 83.03 & 49\% \\
        98 & 98 & 1 & 1 & T1  & 1 & 65.12  & 54\% & 61.41 & 44\% \\

        194 & 98 & 1 & 2 & T25 & 1 & --     & TO   & 98.35  & 51\% \\
        194 & 98 & 1 & 2 & T25 & 3 & --     & TO   & 52.28  & CK[2] \\
        194 & 98 & 1 & 2 & T10 & 1 & --     & 51\% & 135.14 & 47\% \\
        194 & 98 & 1 & 2 & T10 & 2 & 134.76 & 53\% & --     & 51\% \\
        194 & 98 & 1 & 2 & T5  & 1 & 198.39 & 57\% & 154.74 & 47\% \\
        194 & 98 & 1 & 2 & T1  & 1 & 126.66 & 52\% & 58.44  & 53\% \\

        194 & 194 & 1 & 1 & T25 & 1 & 236.74 & 51\%  & 106.37 & 48\% \\
        194 & 194 & 1 & 1 & T25 & 3 & 69.51  & CK[1] & 71.84  & CK[1] \\
        194 & 194 & 1 & 1 & T10 & 1 & 231.69 & 54\%  & 89.52  & 50\% \\
        194 & 194 & 1 & 1 & T10 & 2 & 201.21 & 53\%  & 153.20 & 53\% \\
        194 & 194 & 1 & 1 & T5  & 1 & --     & TO    & 123.93 & 51\% \\
        194 & 194 & 1 & 1 & T1  & 1 & 240.25 & 56\%  & 68.37  & 51\% \\

        290 & 98 & 1 & 3 & T25 & 1 & --     & TO    & 125.44 & 52\% \\
        290 & 98 & 1 & 3 & T25 & 3 & 114.18 & CK[1] & 97.85  & CK[1] \\
        290 & 98 & 1 & 3 & T10 & 2 & --     & TO    & 74.45  & CK[1] \\

        290 & 194 & 1 & 2 & T25 & 1 & --     & 54\%  & 114.80 & 53\% \\
        290 & 194 & 1 & 2 & T25 & 3 & 122.01 & CK[1] & 107.49 & CK[1] \\
        290 & 194 & 1 & 2 & T10 & 2 & 153.29 & CK[1] & 173.39 & CK[1] \\

        290 & 290 & 1 & 1 & T25 & 1 & 159.78 & 49\%  & 244.15 & 52\% \\
        290 & 290 & 1 & 1 & T25 & 3 & 123.87 & CK[1] & 70.64  & CK[1] \\
        290 & 290 & 1 & 1 & T10 & 2 & 164.43 & CK[1] & --     & TO \\
        \hline
    \end{tabular}

    \endgroup

    \caption{Trivium error-model sweep results (runtime in seconds)
    by query depth $L$, error-block length $b_l$, per-block budget
    $T$, power model, and bucket bit width.
    $E_{\max}=\lceil L/b_l\rceil T$ is the maximum modeled
    mismatch count. Power models are abbreviated as ALL,
    T50, T25, T10, T5, and T1.}
    \label{tab:trivium}
\end{table}

\subsubsection{Learning the transition count from traces} We next trained machine-learning models to map one-cycle transition traces to their switching counts $p^{t}$. In the experiments reported here, we use the \texttt{RandomForestClassifier} implementation from scikit-learn as the prediction model, since it had better performance-per-train-time compared to the small neural network competition (this was also seen in \cite{shamsi2023enhancing}). We used a $80/20$ train/test split, where the target label is either a single-wire toggle indicator or a bucketed switching-count label for a selected wire set. Figure~\ref{fig:learnability} compares raw trace correlation against learned prediction accuracy for representative circuits and shows that high-correlation wires are usually also the easiest to predict from traces. The most striking case is Trivium, where the wire $s_{288}$ is learned with 100\% test accuracy by the random-forest model, which forms the basis of the one-wire subset attack discussed later.

\subsubsection{Zero-error Sequential PowerSAT on locked ISCAS circuits} We first evaluate the zero-error setting on the locked sequential ISCAS benchmarks in Table~\ref{tab:bench}, where the queried power values are taken directly from the ideal power model and are assumed to be exact. This is the theoretical setting that can help with security analysis assuming zero query error for the attacker. This isolates the core Sequential PowerSAT procedure from trace corruption and lets us evaluate the effect of subset power models and key-condition simplification on a stable benchmark set. The detailed attack results are reported in Table~\ref{tab:sweep}. Across these runs we track the number of sequential power distinguishers discovered, the time of the last distinguisher, and the final termination mode, which lets us distinguish full functional recovery from mere power-model exhaustion with remaining key ambiguity.

An interesting result here is that wire subset power models, even though they capture only a subset of the circuit, can yield correct key recovery. Another important observation was that sequential PowerSAT is indeed much more complex than the combinational case as expected from the NP-complete to PSPACE complexity jump. When the miter fronts get deep, each query creates a new copy of the circuit unrolled up to the high depth, with PB condition adders between the last two frames. As the depth increases this creates a super-linear growth in the size of the CNF SAT instance. Circuit simplification with ABC can help reduce the size by merging logic from different query constraints, but within one query, the deep unrolled logic does not have as many simplification opportunities.

\subsubsection{Breaking Point-Functions} Combinational PowerSAT can break point-function locking ($C=P(k, x) = (k\overset{?}{=}x)$) in linear queries to the size of the key, when a functional attack requires exponential queries. In the functional case the attacker needs to make amortized $O(2^{|k|-1})$ functional queries to search for an input $x$ that matches unknown $k$ by querying the comparator and waiting for the output to fire. But with PowerSAT, the attack will make power queries that toggle one bit of the input at a time, and check to see (in the error-free query model) how many bit flips occur, which can reveal the value of adjacent key bits one at a time and recover the entire key vector in $O(|k|)$ power queries. We experimented with attaching a comparator to a counter subject to sequential PowerSAT. Here the counter counts up and fires when its value is equal to an unknown key vector. The functional attacker needs to wait $O(2^{|k|})$ sequential cycles/queries to see the key. Sequential PowerSAT interestingly does not yield a sub-exponential query solution here either. Because the upper bits of the counter need to toggle for their interaction with the upper key bits to manifest in the power model. And this requires waiting just as long. So point-functions that are attached to the hidden state can eliminate some of the advantage that toggling power side-channel attacks provides over functional attacks. But if the point-function is connected to controllable inputs, this does reduce to something more resembling of the combinational case.

\subsubsection{Bucketed power-model accuracies and MAEs} We next evaluate bucketed transition-power models, where the learned switching count for a selected wire set is coarsened into a smaller number of discrete buckets before it is fed to Sequential PowerSAT. Figures~\ref{fig:mae} and~\ref{fig:accuracy} report the resulting mean absolute errors and classification accuracies as the bucket count varies. These learned bucket models are then used directly in dedicated Sequential PowerSAT runs. In the accuracy plots, a red checkmark marks runs whose final key enumeration contains the correct key within the final set of size $32$, while a blue checkmark marks the stronger case where enumeration leaves a single correct key. No explicit SAT-level error model is used in these runs. Beyond exact matching, the only recovery step is that when the accumulated key condition becomes unsatisfiable, the flow retreats by one observation, drops the last inconsistent constraint, and then performs final key enumeration.

\subsubsection{Trivium with modeled error} For Trivium we study the post-initialization setting, where the unknown object is the full $288$-bit internal state rather than a short key. In Sequential PowerSAT this state is modeled directly as the hidden key vector. Running the raw sequential miter loop on Trivium would query it step by step and learn, on average, about one key bit per query. This can be seen through settled-key detection, implemented as backbone tests on the remaining SAT instance. Here, however, the miter queries are largely pointless because the Trivium instance has no external input once it is in its autonomous post-init phase, so there is no real benefit to iteratively searching for new input queries. The miter loop instead accumulates many redundant key conditions that can blow up the SAT formula. A better approach is to take one deep sequence trace and solve the resulting condition directly by final key enumeration and settled-key detection. Using the learned one-wire model for $s_{288}$, which attains $100\%$ prediction accuracy, we can launch a single depth-$290$ trace and recover the full hidden state in about $20$ seconds. A key ingredient is key-condition sweeping with ABC, which shrinks the resulting deep key condition by roughly $95\%$ and makes the final solve practical. A complete transition-power model would choke on the same deep trace, because every round would require comparing the power of essentially all Trivium wires rather than a highly learnable subset; we suspect this is what obstructed the authors of \cite{sun2024algebraic}. Table~\ref{tab:trivium} shows what happens once error is introduced into these Trivium flip counts. The degradation is rapid: even modest modeled error budgets quickly destroy key recovery, and only a small fraction of configurations still reach a final state in which the correct key remains present in the enumerated set.

\subsection{Related Work}

Using SAT/SMT to recover keys from cryptographic primitives has been explored in the cryptography literature for more than a decade. These works, from the early ones \cite{renauld2009algebraic} to the more recent \cite{sun2024algebraic}, typically focus on building a system of equations that relates side-channels to the keys and is solved only once. This differs from PowerSAT's loop, which searches for queries and jointly solves for the key and query constraints in a process that can iterate (exponentially) many times.

Part of this discrepancy comes down to the difference in querying demands for cryptographic primitives and generic circuits. A small number of random queries to high-entropy cryptographic functions are typically sufficient to obtain input-output constraints that uniquely identify the correct key. Oftentimes chosen querying is not even part of the threat model (no chosen-plaintext access). This tends to also hold for algebraic side-channel attacks against crypto blocks. In contrast, generic circuits, for instance comparators $C(k, x) = [k\overset{?}{=}x]$, require querying the input space $O(2^{|k|-1})$ times to identify the key. Generic circuits can require complex querying strategies to identify the key. This is what the functional SAT attack against logic locking (OGCL) and PowerSAT do. They unify querying and key-finding into one incrementally growing SAT instance, and when PowerSAT returns an ambiguous key constraint, that is proof (in the error-free theoretical case) that no alternative querying scheme can uniquely learn the correct key from the current $H$. We observe this phenomenon in our Trivium attack, where random queries are sufficient to identify the key but this is not true for generic sequential circuits.

Per the above, while attacking ciphers such as Trivium was not the core goal of our framework, we showcased how the framework can be used for this task. In this vein we cite some closely related notable works. Authors in \cite{kumar2022sidechannel} described algebraic attack formulations against Trivium. Similar to our work, they use ML models to go from trace to Hamming weights (flip counts). They then utilize SMT solvers to model error and search for keys that conform to the Hamming weights (flip counts). However, their approach targets microcontroller implementations of Trivium where the flip count in each cycle is limited by the ALU width of the microcontroller (typically less than 32). Their power model and overall procedure are also manually planned. This focus on 8/16/32-bit microcontroller implementations is common in the ML-based side-channel literature \cite{das2019x}, as this allows CNNs with classifier heads per key or state to remain tractable. The authors in \cite{sun2024algebraic} utilize another manually handcrafted algebraic equation system to target non-microcontroller/ASIC Trivium in its full-state pseudo-random phase via reduction to SAT, but report solver time explosion (something that we also observe when using the full power model of Trivium as a special case in our general automated approach), and report successful key recovery only on microcontroller variants.

To the best of our knowledge, a general automated algebraic side-channel procedure for generic sequential circuits that can be applied both to sequential logic-locking benchmarks and to stream ciphers such as Trivium with little manual work, that naturally discovers the one-wire one-trace attack we report, and that exploits incremental SAT solving and circuit simplification is not present in the literature.

\section{Conclusion}

We presented Sequential PowerSAT, a SAT-based framework for algebraic side-channel analysis of generic sequential circuits. It combines sequential circuit learning, transition-power constraints, and supervised trace mapping while distinguishing functional termination from power-model exhaustion. This distinction lets the procedure either establish functional correctness in the error-free setting or expose residual key ambiguity under a given power abstraction.

Our results show that correlation-guided subset models and learned buckets can be more useful than complete transition-power models because they are both more learnable and more tractable for SAT solving. They recover correct keys or sharply reduce ambiguity on locked ISCAS circuits and enable rapid recovery of Trivium's $288$-bit post-initialization state from a single highly learnable wire model. Key-condition simplification is essential to making the resulting deep Trivium constraint practical. Future work includes stronger error handling, differential extensions, and applications to more complex ciphers.

\clearpage
\bibliographystyle{IEEEtran}
\bibliography{references}

\begin{thebibliography}{10}
\providecommand{\url}[1]{#1}
\csname url@samestyle\endcsname
\providecommand{\newblock}{\relax}
\providecommand{\bibinfo}[2]{#2}
\providecommand{\BIBentrySTDinterwordspacing}{\spaceskip=0pt\relax}
\providecommand{\BIBentryALTinterwordstretchfactor}{4}
\providecommand{\BIBentryALTinterwordspacing}{\spaceskip=\fontdimen2\font plus
\BIBentryALTinterwordstretchfactor\fontdimen3\font minus \fontdimen4\font\relax}
\providecommand{\BIBforeignlanguage}[2]{{%
\expandafter\ifx\csname l@#1\endcsname\relax
\typeout{** WARNING: IEEEtran.bst: No hyphenation pattern has been}%
\typeout{** loaded for the language `#1'. Using the pattern for}%
\typeout{** the default language instead.}%
\else
\language=\csname l@#1\endcsname
\fi
#2}}
\providecommand{\BIBdecl}{\relax}
\BIBdecl

\bibitem{kocher1999differential}
P.~Kocher, J.~Jaffe, and B.~Jun, ``Differential power analysis,'' in \emph{Annual international cryptology conference}.\hskip 1em plus 0.5em minus 0.4em\relax Springer, 1999, pp. 388--397.

\bibitem{brier2004correlation}
E.~Brier, C.~Clavier, and F.~Olivier, ``Correlation power analysis with a leakage model,'' in \emph{International workshop on cryptographic hardware and embedded systems}.\hskip 1em plus 0.5em minus 0.4em\relax Springer, 2004, pp. 16--29.

\bibitem{oren2010algebraic}
Y.~Oren, M.~Kirschbaum, T.~Popp, and A.~Wool, ``Algebraic side-channel analysis in the presence of errors,'' in \emph{International Workshop on Cryptographic Hardware and Embedded Systems}.\hskip 1em plus 0.5em minus 0.4em\relax Springer, 2010, pp. 428--442.

\bibitem{yu2017fast}
C.~Yu, M.~Ciesielski, and A.~Mishchenko, ``Fast algebraic rewriting based on and-inverter graphs,'' \emph{IEEE Transactions on Computer-Aided Design of Integrated Circuits and Systems}, vol.~37, no.~9, pp. 1907--1911, 2017.

\bibitem{carlet2012analysis}
C.~Carlet, J.-C. Faugere, C.~Goyet, and G.~Renault, ``Analysis of the algebraic side channel attack,'' \emph{Journal of Cryptographic Engineering}, vol.~2, no.~1, pp. 45--62, 2012.

\bibitem{sun2024algebraic}
W.~Sun and J.~Guan, ``Algebraic side-channel attacks on trivium stream cipher,'' \emph{IET Communications}, vol.~18, no.~19, pp. 1335--1347, 2024.

\bibitem{renauld2009algebraic}
M.~Renauld and F.-X. Standaert, ``Algebraic side-channel attacks,'' in \emph{International Conference on Information Security and Cryptology}.\hskip 1em plus 0.5em minus 0.4em\relax Springer, 2009, pp. 393--410.

\bibitem{shamsi2019scadec}
K.~Shamsi and Y.~Jin, ``Circuit deobfuscation from power side-channels using psuedo-boolean sat,'' in \emph{Proceedings of the International Conference on Computer Aided Design (ICCAD) (accepted)}.\hskip 1em plus 0.5em minus 0.4em\relax IEEE, 2021.

\bibitem{subramanyan2015evaluating}
P.~Subramanyan, S.~Ray, and S.~Malik, ``Evaluating the security of logic encryption algorithms,'' in \emph{2015 IEEE International Symposium on Hardware Oriented Security and Trust (HOST)}.\hskip 1em plus 0.5em minus 0.4em\relax IEEE, 2015, pp. 137--143.

\bibitem{MGT15}
M.~El~Massad, S.~Garg, and M.~V. Tripunitara, ``Integrated circuit (ic) decamouflaging: Reverse engineering camouflaged ics within minutes,'' in \emph{Network and Distributed System Security Symposium (NDSS)}, 2015.

\bibitem{el2017reverse}
------, ``Reverse engineering camouflaged sequential circuits without scan access,'' in \emph{2017 IEEE/ACM International Conference on Computer-Aided Design (ICCAD)}.\hskip 1em plus 0.5em minus 0.4em\relax IEEE, 2017, pp. 33--40.

\bibitem{shamsi2019kc2}
K.~Shamsi, M.~Li, D.~Z. Pan, and Y.~Jin, ``Kc2: Key-condition crunching for fast sequential circuit deobfuscation,'' in \emph{2019 Design, Automation \& Test in Europe Conference \& Exhibition (DATE)}.\hskip 1em plus 0.5em minus 0.4em\relax IEEE, 2019, pp. 534--539.

\bibitem{HOST17AppSAT}
K.~Shamsi, M.~Li, T.~Meade, Z.~Zhao, D.~Z. Pan, and Y.~Jin, ``{AppSAT}: Approximately deobfuscating integrated circuits,'' in \emph{Proc. IEEE Int. Symp. on Hardware Oriented Security and Trust}, 2017, pp. 46--51.

\bibitem{shamsi2023enhancing}
K.~Shamsi and G.~Zhao, ``Enhancing solver-based generic side-channel analysis with machine learning,'' in \emph{Proceedings of the Great Lakes Symposium on VLSI 2023}, 2023, pp. 345--350.

\bibitem{ahmed2025improving}
S.~Ahmed, D.~Jain, and K.~Shamsi, ``Improving error tolerance and scalability in pseudo-boolean sat-based generic side-channel analysis,'' in \emph{2025 IEEE International Test Conference (ITC)}.\hskip 1em plus 0.5em minus 0.4em\relax IEEE, 2025, pp. 434--437.

\bibitem{ishai2003private}
Y.~Ishai, A.~Sahai, and D.~Wagner, ``Private circuits: Securing hardware against probing attacks,'' in \emph{Annual International Cryptology Conference}.\hskip 1em plus 0.5em minus 0.4em\relax Springer, 2003, pp. 463--481.

\bibitem{chari2002template}
S.~Chari, J.~R. Rao, and P.~Rohatgi, ``Template attacks,'' in \emph{International Workshop on Cryptographic Hardware and Embedded Systems}.\hskip 1em plus 0.5em minus 0.4em\relax Springer, 2002, pp. 13--28.

\bibitem{das2019x}
D.~Das, A.~Golder, J.~Danial, S.~Ghosh, A.~Raychowdhury, and S.~Sen, ``X-deepsca: Cross-device deep learning side channel attack,'' in \emph{Proceedings of the 56th Annual Design Automation Conference 2019}, 2019, pp. 1--6.

\bibitem{kumar2022sidechannel}
S.~Kumar, V.~A. Dasu, A.~Baksi, S.~Sarkar, D.~Jap, J.~Breier, and S.~Bhasin, ``Side channel attack on stream ciphers: A three-step approach to state/key recovery,'' \emph{IACR Transactions on Cryptographic Hardware and Embedded Systems}, pp. 166--191, 2022.

\bibitem{minisat2009}
N.~S{\"o}rensson and N.~E{\'e}n, ``Minisat 2.1 and minisat++ 1.0-sat race 2008 editions,'' \emph{SAT}, p.~31, 2009.

\bibitem{cadical}
\BIBentryALTinterwordspacing
``The cadical sat solver.'' [Online]. Available: \url{https://github.com/arminbiere/cadical}
\BIBentrySTDinterwordspacing

\bibitem{ABC}
\BIBentryALTinterwordspacing
ABC: System for Sequential Logic Synthesis and Formal Verification. [Online]. Available: \url{https://github.com/berkeley-abc/abc}
\BIBentrySTDinterwordspacing

\bibitem{chipwhisperer_s6lx9}
\BIBentryALTinterwordspacing
``Chipwhisperer cw308t s6lx9 target.'' [Online]. Available: \url{https://chipwhisperer.readthedocs.io/en/latest/chipwhisperer-target-cw308t/CW308T_S6LX9/README.html}
\BIBentrySTDinterwordspacing

\end{thebibliography}
\end{document}